\documentclass[aps,prl,reprint,superscriptaddress,amsmath,amssymb,floatfix,longbibliography]{revtex4-2}

\usepackage{graphicx}
\graphicspath{{figures/}}
\usepackage{xcolor}
\usepackage{bm}
\usepackage[
    colorlinks=true,
    citecolor=blue,
    linkcolor=blue,
    urlcolor=blue
]{hyperref}

\begin{document}

\title{Pumping Thermal Motion into a Phonon Laser via Coherent Excitation Addition}

\author{Yu Zheng}
\affiliation{Laboratory of Quantum Information, University of Science and Technology of China, Hefei 230026, China}
\affiliation{CAS Center for Excellence in Quantum Information and Quantum Physics, University of Science and Technology of China, Hefei 230026, China}
\affiliation{Anhui Province Key Laboratory of Quantum Network, University of Science and Technology of China, Hefei 230026, China}

\author{Lyu-Hang Liu}
\affiliation{Laboratory of Quantum Information, University of Science and Technology of China, Hefei 230026, China}
\affiliation{CAS Center for Excellence in Quantum Information and Quantum Physics, University of Science and Technology of China, Hefei 230026, China}
\affiliation{Anhui Province Key Laboratory of Quantum Network, University of Science and Technology of China, Hefei 230026, China}

\author{Yuan Tian}
\affiliation{Laboratory of Quantum Information, University of Science and Technology of China, Hefei 230026, China}
\affiliation{CAS Center for Excellence in Quantum Information and Quantum Physics, University of Science and Technology of China, Hefei 230026, China}
\affiliation{Anhui Province Key Laboratory of Quantum Network, University of Science and Technology of China, Hefei 230026, China}

\author{Long Wang}
\affiliation{Laboratory of Quantum Information, University of Science and Technology of China, Hefei 230026, China}
\affiliation{CAS Center for Excellence in Quantum Information and Quantum Physics, University of Science and Technology of China, Hefei 230026, China}
\affiliation{Anhui Province Key Laboratory of Quantum Network, University of Science and Technology of China, Hefei 230026, China}

\author{Xu-Yuan Cheng}
\affiliation{Laboratory of Quantum Information, University of Science and Technology of China, Hefei 230026, China}
\affiliation{CAS Center for Excellence in Quantum Information and Quantum Physics, University of Science and Technology of China, Hefei 230026, China}
\affiliation{Anhui Province Key Laboratory of Quantum Network, University of Science and Technology of China, Hefei 230026, China}

\author{Xiang-Dong Chen}
\affiliation{Laboratory of Quantum Information, University of Science and Technology of China, Hefei 230026, China}
\affiliation{CAS Center for Excellence in Quantum Information and Quantum Physics, University of Science and Technology of China, Hefei 230026, China}
\affiliation{Anhui Province Key Laboratory of Quantum Network, University of Science and Technology of China, Hefei 230026, China}
\affiliation{Hefei National Laboratory, University of Science and Technology of China, Hefei 230088, China}

\author{Guang-Can Guo}
\affiliation{Laboratory of Quantum Information, University of Science and Technology of China, Hefei 230026, China}
\affiliation{CAS Center for Excellence in Quantum Information and Quantum Physics, University of Science and Technology of China, Hefei 230026, China}
\affiliation{Anhui Province Key Laboratory of Quantum Network, University of Science and Technology of China, Hefei 230026, China}
\affiliation{Hefei National Laboratory, University of Science and Technology of China, Hefei 230088, China}

\author{Fang-Wen Sun}
\email{fwsun@ustc.edu.cn}
\affiliation{Laboratory of Quantum Information, University of Science and Technology of China, Hefei 230026, China}
\affiliation{CAS Center for Excellence in Quantum Information and Quantum Physics, University of Science and Technology of China, Hefei 230026, China}
\affiliation{Anhui Province Key Laboratory of Quantum Network, University of Science and Technology of China, Hefei 230026, China}
\affiliation{Hefei National Laboratory, University of Science and Technology of China, Hefei 230088, China}

\date[Dated ]{\today}

\begin{abstract}

High thermal mode occupation alone cannot establish laser coherence, which typically requires intracavity gain. Incoherent thermal pumping introduces randomly phased excitations and produces only a heated thermal state. Here we employ coherent excitation addition to pump a thermal mechanical mode into a phonon-lasing state, requiring neither an inverted medium nor a cavity. We realize this with a silica microsphere levitated in an asymmetric dual-beam trap at atmospheric pressure. A phase-matched push--pull optical force provides mechanical gain, while energy-dependent feedback saturates it at a finite amplitude. Increasing coherent pumping drives the mode from thermal Brownian motion to phonon lasing, with the linewidth narrowing from $12.9\,\mathrm{kHz}$ to $5.46\,\mathrm{Hz}$ and the zero-delay second-order correlation $g^{(2)}(0)$ falling from $1.983$ toward unity. These results demonstrate that laser coherence can be achieved through external coherent excitation addition, complementing the conventional cavity-based scheme with a gain medium. This approach also enables precise frequency measurement under strong environmental decoherence.
\end{abstract}

\maketitle

\textit{Introduction.---}
A highly occupied thermal mode contains many excitations but has no stable phase reference and retains large relative occupation fluctuations~\cite{Wiseman2016LaserPrinciples,Glauber1963Coherence}.
Simply increasing the thermal population therefore adds energy without establishing a stable coherent oscillation, whereas conventional lasers generate coherent light using
an optical gain medium and cavity feedback~\cite{Schawlow1958Masers,Scully1967LaserTheory}.
This contrast raises the question of whether
laser coherence can be constructed directly from a
thermal mode by controlling how energy is supplied to
it, rather than by reproducing the conventional optical laser
architecture.

\begin{figure*}[!t]
    \centering
  \includegraphics[width=\textwidth]{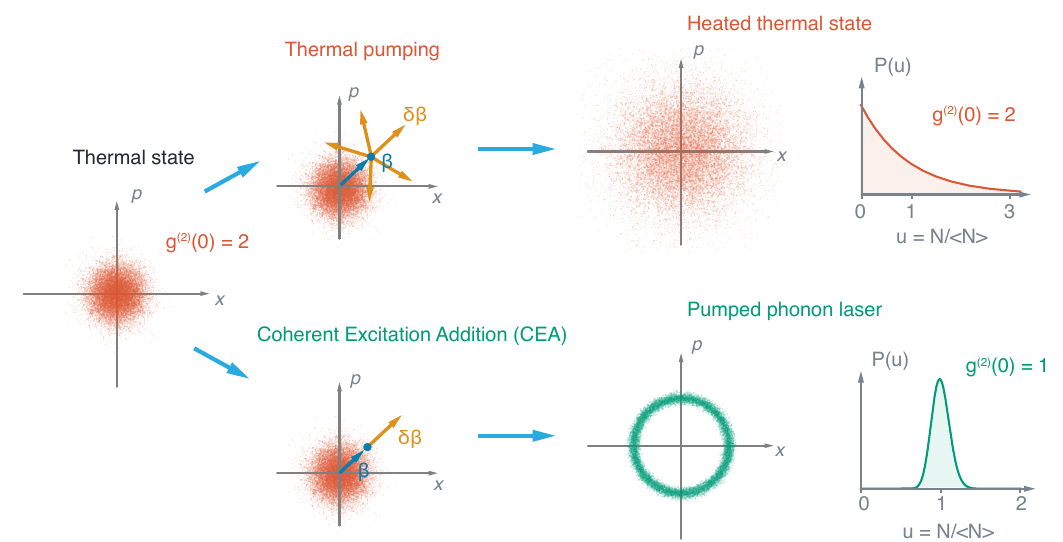}
  \caption{Principle of coherent excitation addition (CEA). The same initial thermal state is subjected to two pumping processes. In the upper branch, thermal pumping adds randomly directed increments $\delta\beta$ to the complex mechanical amplitude $\beta$, producing a broader thermal distribution with $g^{(2)}(0)\simeq2$. In the lower branch, CEA adds $\delta\beta$ in phase with $\beta$, reinforcing the instantaneous mechanical oscillation. Together with energy-dependent gain saturation, this produces a finite-amplitude phonon-lasing state, represented by an annular phase-space distribution, with $g^{(2)}(0)\simeq1$. The rightmost plots show the normalized-occupation distribution $P(u)$, with $u=N/\langle N\rangle$, which is exponential for the heated thermal state and narrowly peaked around $u=1$ for the phonon-lasing state.}
  \label{fig:principle}
\end{figure*}

A central ingredient of laser action is the coherent reinforcement of an already occupied mode. The added excitations must be indistinguishable from and in phase with the occupied mode to yield constructive interference, as in stimulated emission within a gain medium even without a cavity~\cite{Sun2007StimulatedEmissionInterference,Scully1997QuantumOptics}.
Here we construct a phonon laser with optical levitation using such coherent excitation addition (CEA). As illustrated in Fig.~\ref{fig:principle}, CEA adds an increment $\delta\beta$ in phase with the instantaneous complex mechanical amplitude $\beta$, whereas thermal pumping adds randomly phased increments.
For a levitated particle, the trapping potential itself confines a well-defined mechanical mode, so the central issue is how energy is supplied to that mode~\cite{Ashkin1970RadiationPressure,Millen2020LevitatedOptomechanics,Gonzalez2021Levitodynamics}.
The measured mechanical motion can therefore provide the phase reference for feedback, allowing the pumping force to follow the oscillator as its phase evolves~\cite{Gieseler2012ParametricFeedback,Zheng2019DigitalParametricFeedback,Vovrosh2017ParametricFeedback}.
This phase-matched phonon pumping coherently reinforces the existing oscillation, in contrast to the stochastic energy exchange between the oscillator and its thermal environment.
The feedback loop therefore provides mechanical gain without requiring an optical cavity or a separate optical gain medium~\cite{Pettit2019OpticalTweezerPhononLaser}.
Such laser-like mechanical coherence can thus be viewed as the result of reorganizing the energy flow into an initially thermal mode, with phase-matched pumping coherently reinforcing the oscillation and energy-dependent stabilization regulating its amplitude.

However, strong coupling to a thermal environment introduces both viscous damping and stochastic energy exchange, perturbing the mechanical phase and placing coherent pumping in competition with dissipation and thermal noise~\cite{Li2010BrownianVelocity,Millen2014BrownianTemperature}.
Atmospheric pressure therefore provides a stringent regime for testing coherent-state construction under sustained gas damping and thermal forcing.
The objective is to transform an initially thermal mechanical mode into a phonon-lasing state by increasing coherent pumping while leaving the gas environment unchanged.
This transition is characterized by the simultaneous emergence of a stable finite-amplitude oscillation, spectral narrowing, and reduced relative occupation fluctuations~\cite{Kuang2023NonlinearPhononLasers,Xiao2020HigherOrderCorrelations,Vahala2009PhononLaser,Grudinin2010PhononLaser}.

In this work, we pump the thermal motion into a phonon laser using energy-dependent push--pull (PP) optical feedback on a silica microsphere levitated in an asymmetric dual-beam trap.
To realize CEA at atmospheric pressure, anticorrelated modulation of the two counterpropagating beams produces a strong calibrated axial force whose phase controls mechanical gain and whose energy-dependent strength stabilizes the oscillation.  Increasing the coherent pumping drives the system from thermal Brownian motion into a feedback-sustained, free-running phonon-lasing state.
Across the transition, the oscillator develops a stable finite amplitude, its spectral response undergoes pronounced narrowing, and the zero-delay second-order correlation $g^{(2)}(0)$ evolves from the thermal value toward unity together with a marked suppression of relative energy fluctuations.
Over the same finite measurement time and under identical sampling conditions, the free-running phonon-lasing state exhibits substantially smaller frequency fluctuations than thermal motion, enabling precise finite-time frequency readout for particle characterization and sensing under strong ambient damping.
These results establish coherent reinforcement of an occupied mechanical mode, combined with gain saturation, as a route from thermal motion to free-running phonon lasing under strong environmental decoherence.

\begin{figure}[!tb]
    \centering
  \includegraphics[width=\columnwidth]{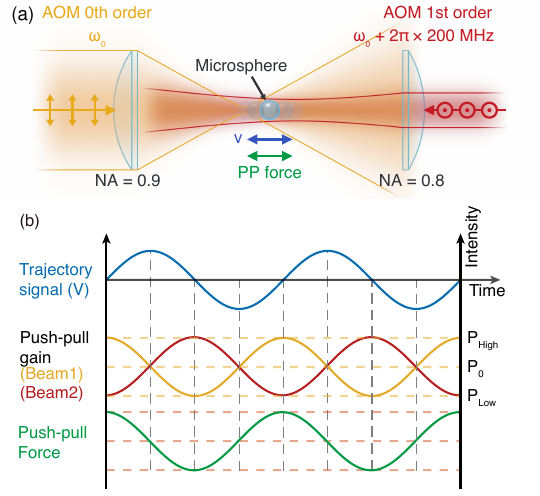}
  \caption{Experimental implementation of CEA through push--pull (PP) optical feedback. (a) A silica microsphere is trapped between the displaced foci of the tightly focused zeroth-order beam and the weakly focused first-order beam. Double arrows and circled dots indicate orthogonal linear polarizations. The blue and green arrows denote axial velocity and PP force, respectively. (b) Anticorrelated modulation of the two counterpropagating beams makes their axial force modulations add constructively, strengthening the actuation used to compensate for gas damping. With rightward motion defined as positive, the PP force is positive when the gold beam is strongest. In the phase shown, the force is in phase with the axial velocity and provides gain; shifting the feedback phase by $\pi$ provides cooling.}
  \label{fig:setup}
\end{figure}

\textit{Coherent excitation addition to lasing.---}
We implement CEA through PP optical feedback, using the measured motion of the levitated particle to control the axial force in an asymmetric dual-beam optical trap, as shown in Fig.~\ref{fig:setup}(a)~\cite{Chen2022AsymmetricDualBeam,Ranjit2015Attonewton}.
At atmospheric pressure, the large gas damping rate $\Gamma_0$ imposes a correspondingly large energy loss per oscillation cycle, requiring sufficiently strong phase-matched actuation to sustain the oscillation.
Homodyne detection of the forward-scattered light provides the displacement signal, which is phase-shifted to generate a feedback waveform in phase with the particle's axial velocity~\cite{Zheng2019ThreeDimensionalPosition}.
This waveform drives a single acousto-optic modulator (AOM). Its tightly focused zeroth-order beam and weakly focused first-order beam counterpropagate with orthogonal polarizations and trap a silica microsphere approximately $1.14\,\mu\mathrm{m}$ in diameter between their foci in Fig.~\ref{fig:setup}(a) (see Fig.~S1 in the Supplementary Material for the optical layout and feedback loop).
This asymmetric focusing improves trapping stability while increasing the axial eigenfrequency to $\Omega_0/(2\pi)\simeq 38.6\,\mathrm{kHz}$.
Modulating the AOM naturally redistributes power between these two orders, so increasing the power of one beam decreases that of the other and makes the changes in their opposing scattering forces add constructively, producing an axial push--pull force.
The PP scheme therefore combines the force modulation from both beams to provide the coherent energy input needed to compensate for dissipation associated with $\Gamma_0$, as illustrated in Fig.~\ref{fig:setup}(b).
When this force is in phase with the axial velocity, it performs positive work over each oscillation cycle, implementing CEA to reinforce the existing mechanical motion.

To sustain a stable finite amplitude, we make the feedback strength depend on the mechanical energy. We implement this energy dependence through the signed modulation
\begin{equation}
    \tilde{\eta}(N)=\eta_a-\eta_c N,
    \label{eq:energy-dependent-feedback}
\end{equation}
where $N$ denotes the mechanical energy in phonon number, $\eta_a\geq0$ sets the pumping strength, and $\eta_c\geq0$ sets the additional damping strength for stabilization.
The power-modulation depth is $\eta(N)=|\tilde{\eta}(N)|$; positive and negative $\tilde{\eta}$ select the gain phase and its $\pi$-shifted damping phase, respectively, injecting and extracting phonons~\cite{Tebbenjohanns2019ColdDamping,Li2011MillikelvinCooling}.
As the oscillation energy increases, the $\eta_c N$ term progressively offsets the pumping contribution $\eta_a$, reducing the mechanical gain.
Together with gas damping, this energy-dependent reduction of the driving force stabilizes a finite amplitude in the self-oscillating regime~\cite{Pettit2019OpticalTweezerPhononLaser,Zheng2023ArbitraryNESS}.
Increasing $\eta_a$ at fixed $\eta_c$ enhances the coherent pumping within the same stabilization scheme, thereby changing the mean phonon occupation.
To quantify the coherent energy input, we calibrate the conversion from power-modulation depth to axial force.
Calibration of the axial response to sinusoidal optical modulation yields the force-conversion coefficient $\mathcal K_\eta=F_{\mathrm{pk}}/\eta=114.5\,\mathrm{pN}$, where $F_{\mathrm{pk}}$ is the peak axial force and $\eta$ is the dimensionless power-modulation depth of the tightly focused beam.
The modulation-depth calibration and force-response measurements are described in Secs.~S2--S4 and Fig.~S2 of the Supplementary Material.

We quantify CEA by the coherent excitation addition rate $R_{\mathrm{CEA}}$, defined as the mean pumping power divided by the phonon energy,
\begin{equation}
    R_{\mathrm{CEA}}
    \equiv
    \frac{\langle F_p(t)v(t)\rangle}{\hbar\Omega_0},
    \label{eq:phonon-injection-rate}
\end{equation}
where $\Omega_0$ is the axial eigenfrequency, $F_p(t)$ is the pumping component of the feedback force, $v(t)$ is the axial velocity, and the brackets denote a time average.
Here $F_p$ denotes only the component whose phase is set by the pumping strength $\eta_a$; the energy-dependent term $\eta_cN$ provides a separate damping channel and is not counted in $R_{\mathrm{CEA}}$.
For approximately sinusoidal motion near $\Omega_0$, with peak amplitude $A(t)$ and a pumping-force phase $\phi_p(t)$ relative to the velocity, cycle averaging gives
\begin{equation}
    R_{\mathrm{CEA}}
    \simeq
    \frac{\mathcal K_\eta\eta_a}{2\hbar}
    \left\langle A(t)\cos\phi_p(t)\right\rangle.
    \label{eq:injection-rate-calibration}
\end{equation}
Under phase-matched pumping, $\phi_p\simeq0$, this reduces to $R_{\mathrm{CEA}}\simeq\mathcal K_\eta\eta_a\langle A\rangle/(2\hbar)$.
The pumping rate therefore accounts for both the applied pumping strength and the mechanical motion on which the force performs work.
In steady state, the net feedback gain balances gas damping, so the signed modulation remains positive at the stabilized amplitude.

\begin{figure*}[!t]\centering\includegraphics[width=\textwidth]{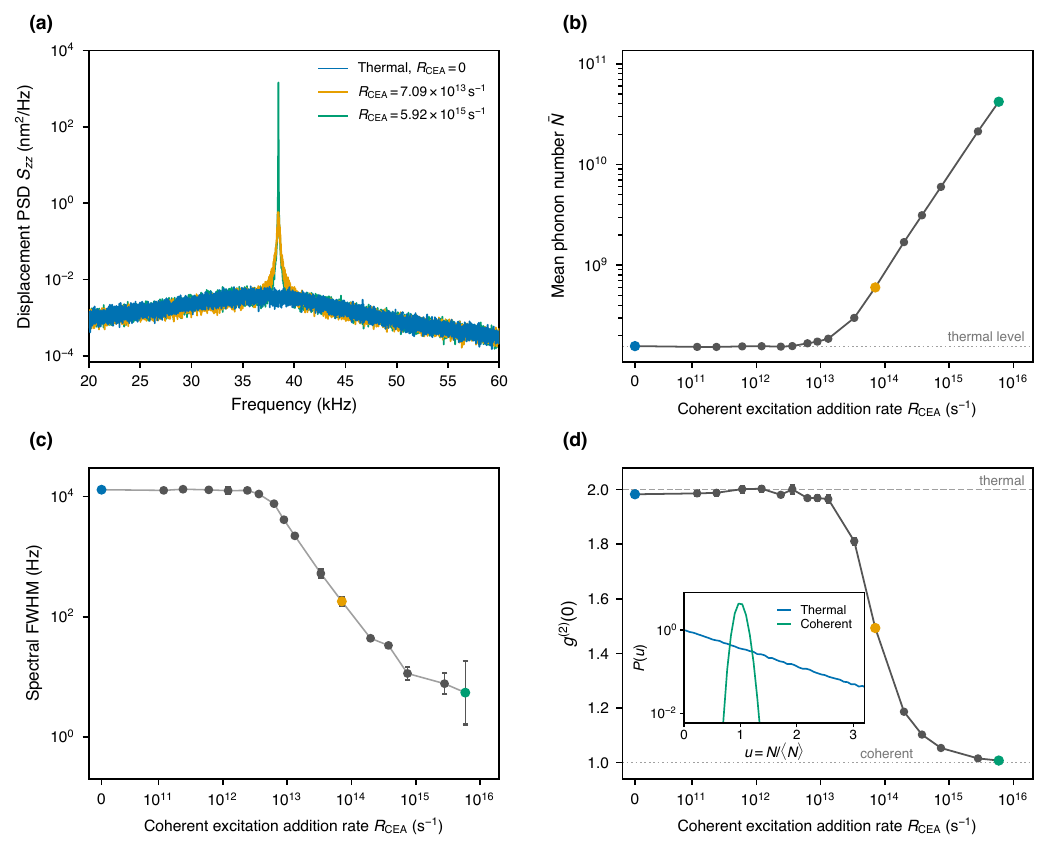}\caption{Phonon-lasing transition driven by CEA at $1012\,\mathrm{mbar}$. (a) Calibrated axial displacement power spectral densities at $R_{\mathrm{CEA}}=0$, $7.09\times10^{13}\,\mathrm{s}^{-1}$, and $5.92\times10^{15}\,\mathrm{s}^{-1}$. (b) Measured mean phonon number $\bar N$ versus the coherent excitation addition rate $R_{\mathrm{CEA}}$; the dotted line marks the thermal level. (c) Spectral FWHM versus $R_{\mathrm{CEA}}$. (d) Measured $g^{(2)}(0)$, with thermal and coherent reference levels; the inset compares the endpoint normalized-occupation distributions $P(u)$ for $u=N/\langle N\rangle$. The displayed scan ends at the free-running state used in Fig.~\ref{fig:frequency-stability}. Error bars show measurement uncertainties.}\label{fig:threshold-coherence}\end{figure*}

We use $R_{\mathrm{CEA}}$ to parameterize the scan obtained by increasing $\eta_a$ at fixed $\eta_c$ and a gas pressure of $1012\,\mathrm{mbar}$.
The corresponding spectra and occupation statistics characterize the evolution of the initially thermal mode under increasing CEA.
Figure \ref{fig:threshold-coherence}(a) shows the calibrated axial displacement spectra at $R_{\mathrm{CEA}}=0$, $7.09\times10^{13}\,\mathrm{s}^{-1}$, and $5.92\times10^{15}\,\mathrm{s}^{-1}$.
With increasing coherent pumping, the broad thermal resonance gives way to a spectrum dominated by a narrow oscillation peak.
Figure \ref{fig:threshold-coherence}(b) tracks the accompanying growth in mean phonon occupation.
At zero coherent pumping ($R_{\mathrm{CEA}}=0$), the mechanical mode has a mean phonon occupation of $\bar N_{\mathrm{th}}=1.576\times10^8$, which sets the dotted thermal reference level.
Increasing coherent pumping drives the mode from this thermal baseline into a stabilized finite-amplitude oscillation, with $\bar N=4.195\times10^{10}$ at the highest pumping shown, $R_{\mathrm{CEA}}=5.92\times10^{15}\,\mathrm{s}^{-1}$.

Figure \ref{fig:threshold-coherence}(c) quantifies the spectral narrowing. The full width at half maximum (FWHM) decreases from $12.9\,\mathrm{kHz}$ for thermal motion to $5.46\,\mathrm{Hz}$ at the highest pumping shown.
This linewidth reduction provides a spectral signature of enhanced temporal coherence in the stabilized finite-amplitude state~\cite{Demir2000PhaseNoise}.
Figure \ref{fig:threshold-coherence}(d) shows the evolution of the zero-delay correlation $g^{(2)}(0)$.
At zero pumping, $g^{(2)}(0)=1.983$ is close to the thermal reference value of $2$, indicating large relative occupation fluctuations~\cite{Glauber1963Coherence,Xiao2020HigherOrderCorrelations}.
With increasing $R_{\mathrm{CEA}}$, the correlation approaches the coherent reference level of unity, reaching $1.0076$ at the highest pumping shown.
Here $g^{(2)}(0)$ is obtained from the measured occupation statistics at a fixed detection bandwidth and integration time, and its excess over unity equals the normalized occupation variance $\mathrm{Var}(N)/\bar N^2$; the value $1.0076$ therefore corresponds to relative occupation fluctuations of about $8.7\%$, rather than to a quantum-limited coherent state, which at $\bar N=4.2\times10^{10}$ would differ from unity by $1/\bar N\approx2.4\times10^{-11}$ and is far below the resolution of the present measurement.
The inset compares the endpoint distributions $P(u)$, with $u=N/\langle N\rangle$. The broad thermal distribution at zero pumping becomes a narrow peak near $u=1$ in the phonon-lasing state.
These statistical changes accompany phase-matched energy delivery and energy-dependent amplitude stabilization.
Because the pumping force follows the mechanical phase, the added excitations reinforce the existing oscillation.

The onset of phonon lasing is governed by the competition between coherent pumping and gas damping.
The spectral width, mean occupation, and $g^{(2)}(0)$ depart from their thermal baselines at slightly different pumping strengths, reflecting their different sensitivities to the onset of coherence.
Together, the stable finite amplitude, spectral narrowing, and suppressed relative occupation fluctuations support the identification of a feedback-sustained phonon-lasing state~\cite{Pettit2019OpticalTweezerPhononLaser,Zheng2023ArbitraryNESS,Xiao2020HigherOrderCorrelations}.

\begin{figure}[!tb]
    \centering
  \includegraphics[width=\columnwidth]{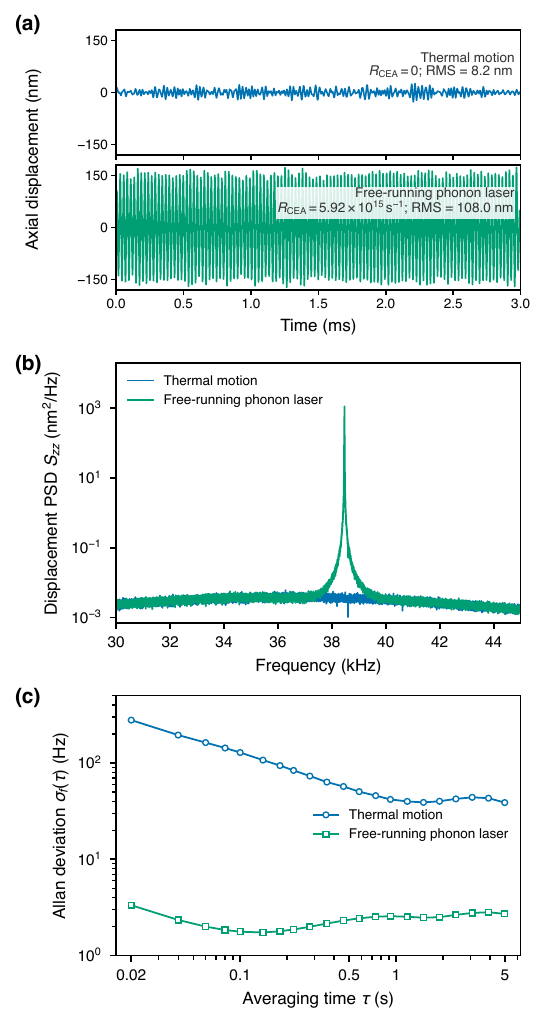}
  \caption{Comparison of frequency measurements for thermal motion and free-running phonon lasing sustained by CEA. (a) Axial trajectories of thermal motion ($R_{\mathrm{CEA}}=0$) and free-running phonon lasing ($R_{\mathrm{CEA}}=5.92\times10^{15}\,\mathrm{s}^{-1}$). RMS denotes the root-mean-square displacement, approximately $8.2\,\mathrm{nm}$ and $108.0\,\mathrm{nm}$ for the two states, respectively. (b) Displacement power spectral densities of the two states. (c) Frequency measurement deviations of the two states, characterized by the Allan deviation.}
  \label{fig:frequency-stability}
\end{figure}

\textit{Finite-time frequency precision.---}The eigenfrequency of a levitated particle carries information about particle properties such as mass, size, density, and refractive index. At atmospheric pressure, however, gas damping broadens the thermal spectrum, making the oscillation frequency difficult to read precisely~\cite{BergSorensen2004PowerSpectrum,Gieseler2013ThermalNonlinearities}; similar damping-induced broadening also arises in other resonant systems, such as microcantilevers and nanomechanical resonators operating in viscous fluids or ambient gas~\cite{Sader1998FrequencyResponse,Ekinci2004UltimateLimits,Svitelskiy2009PressurizedFluid}, degrading frequency-based measurements and sensing performance. In the trajectories shown in Fig.~\ref{fig:frequency-stability}(a), the thermal motion exhibits irregular amplitude fluctuations, whereas the free-running phonon laser sustains oscillations of much larger amplitude. Together with the spectral narrowing seen in Fig.~\ref{fig:frequency-stability}(b), this sustained motion suggests that phonon lasing could improve short-time eigenfrequency readout.

Because power spectral density (PSD) fits depend on the choice of fitting parameters, we use a lagged complex autocorrelation estimator for robust frequency readout. The estimator yields a frequency estimate every $20\,\mathrm{ms}$ for each trajectory. We quantify fluctuations in the frequency estimates by their Allan deviation, as shown in Fig.~\ref{fig:frequency-stability}(c), demonstrating that the phonon-lasing state provides substantially higher frequency-readout precision than thermal motion at the same measurement time~\cite{Sansa2016FrequencyFluctuations,Sadeghi2020FrequencyFluctuations} (see Sec.~S5 of the Supplementary Material for the calculation details). At an averaging time of $20\,\mathrm{ms}$, the frequency measurement deviations are $3.34\,\mathrm{Hz}$ for the phonon-lasing state and $278.56\,\mathrm{Hz}$ for thermal motion, corresponding to an approximately $83.4$-fold improvement in precision. The phonon-lasing state achieves its best performance on an averaging timescale of approximately $0.1\,\mathrm{s}$, with the Allan deviation reaching $1.74\,\mathrm{Hz}$ at $0.14\,\mathrm{s}$. As the averaging time increases, the thermal-state measurement deviation generally decreases, but its frequency-readout precision remains far below that of the phonon-lasing state. At $4.98\,\mathrm{s}$, the Allan deviations are $38.81\,\mathrm{Hz}$ and $2.71\,\mathrm{Hz}$, respectively. Beyond its optimum averaging time, the phonon-lasing state shows no further improvement in precision, possibly because slow drift of the natural frequency limits the benefit of longer integration~\cite{Riley2008FrequencyStability}.

\textit{Discussion and Conclusion.---}
We demonstrate that coherent excitation addition can convert thermal motion into free-running phonon lasing in an optically levitated microsphere at atmospheric pressure. The distinction between thermal pumping and CEA lies in the phase of the added excitations. Randomly phased additions broaden the thermal distribution, whereas additions in phase with the motion build up the oscillation without imposing an external frequency reference. This provides a route to laser coherence that complements conventional cavity-based schemes with a gain medium. 

The constructed state is sustained by the balance between coherent pumping, gas damping, and energy-dependent stabilization. Its persistence at atmospheric pressure shows that this state construction remains effective under sustained gas damping and thermal forcing, without requiring high-vacuum isolation. The improved frequency readout highlights the potential of phonon lasing under strong environmental decoherence for precision characterization of an oscillator~\cite{Ramos2008PhotothermalSelfExcitation,Yabuno2014SelfExcitedViscometer}. This framework also provides a basis for exploring how pumping and stabilization can be optimized together~\cite{Milburn2020ThermodynamicsClocks,Pearson2021ClockCost}.

\paragraph*{Data availability.}
The data that support the findings of this study are available from the
corresponding author upon reasonable request.

\begin{acknowledgments}
This work was supported by the National Natural Science Foundation of China (Nos. 62225506, 12104438), Chinese Academy of Sciences Project for Young Scientists in Basic Research (No. YSBR-049), Quantum Science and Technology-National Science and Technology Major Project (No. 2021ZD0303200), USTC Major Frontier Research Program (LS2030000002) and the Fundamental Research Funds for the Central Universities.
\end{acknowledgments}

\bibliography{references}

\end{document}